\documentclass[letterpaper, preprint, paper,11pt]{AAS}	

\usepackage{bm}
\usepackage{amsmath}
\usepackage[colorlinks=true, pdfstartview=FitV, linkcolor=black, citecolor= black, urlcolor= black]{hyperref}
\usepackage{overcite}
\usepackage{footnpag}			      	

\usepackage{float}

\usepackage{nicefrac}

\usepackage{multirow}

\usepackage{cleveref}

\crefname{equation}{}{}

\usepackage{arydshln,leftidx,mathtools}

\usepackage{booktabs}
\usepackage{siunitx}

\usepackage{stackengine}
\stackMath

\usepackage{breqn}

\usepackage{bm}

\usepackage{diagbox}

\usepackage{tablefootnote}
\usepackage{threeparttable}

\usepackage{xcolor}

\newcommand{\RNum}[1]{\uppercase\expandafter{\romannumeral #1\relax}}

\usepackage{enumitem}
\usepackage{makecell}
\usepackage{textcomp}

\usepackage{tablefootnote}
\usepackage{threeparttable}

\usepackage{subcaption}

\usepackage[intoc]{nomencl} 
\usepackage{bm}       
\usepackage{mathrsfs} 

\usepackage{multirow}
\usepackage{wrapfig}
\usepackage{epsfig}
\usepackage{framed}

\usepackage{amsmath,amssymb,amsfonts,mathrsfs,bm}
\usepackage{extract}
\usepackage{fancyhdr}

\usepackage{hyperref}
\usepackage{amsmath}

\usepackage{algorithm}
\usepackage{algpseudocode}
\usepackage{float}

\usepackage{amssymb}

\PaperNumber{26-613}

\begin{document}

\title{Distributed Unscented Kalman Filter (UKF) based navigation for absolute state estimation in multi-spacecraft formation}

\author{Mattia Li Vigni\thanks{Research Assistant, Department of Mechanical and Aerospace Engineering, Politecnico di Torino, Corso Duca degli Abruzzi 24, 10129, Turin, Italy. Email: mattia.livigni@studenti.polito.it},  
Simone Servadio\thanks{Assistant Professor, Department of Aerospace Engineering, Iowa State University, Ames, IA 50011, USA. Email: servadio@iastate.edu}
}

\maketitle{}

\begin{abstract}
This paper examines navigation techniques in a satellite constellation through Unscented Kalman Filter-based (UKF) state estimation. A master-slave configuration is used, in which master satellites determine their absolute states with absolute measurement, and slaves measure their relative states with respect to masters. The UKF exploits nonlinear two-body dynamics and handles measurement nonlinearities. Monte Carlo simulations with 1,000 samples demonstrate filter consistency and convergence, yielding accurate absolute-state estimates for both master and slave spacecraft

\end{abstract}

\section{Introduction}
\label{sec:introduction}

Recent years have seen increasing interest in satellite formation-flying and constellation missions owing to the wide range of applications they enable [\citen{bandyopadhyay2016review, curzi2020large, 11068587}]. In this framework, accurate relative navigation is essential for multi-spacecraft coordination.

The Kalman Filter (KF) [\citen{Kalman1960KF, kalman1961new}] is the optimal estimator for linear Gaussian systems. However, most problems of interest in aerospace applications involve nonlinearities in the dynamics and/or measurement models. Many techniques have therefore been developed to address nonlinearities in estimation. One of the most widely used is the Extended Kalman Filter (EKF) [\citen{gelb1974applied}], which linearizes the dynamics and measurement equations about the current estimate and applies the standard Kalman filter equations to the resulting linear system. In problems with significant nonlinearities, however, this linearization assumption may fail to produce a valid estimate [\citen{junkins2004nonlinear}]. Alternative approaches include the Unscented Kalman Filter (UKF) [\citen{847726, julier2004unscented}], which propagates a set of carefully chosen deterministic samples (the sigma points) through the true nonlinear dynamics, achieving superior accuracy compared to the EKF in highly nonlinear regimes.

A relevant field of application is spacecraft formation flying and relative navigation, where linearized equations of motion expressed in a local reference frame are commonly employed. Various formulations leveraging the KF, EKF, and UKF have been proposed in this context [\citen{FRASER2021700, Zhang_Li_Yang_Zhang_Cai_Qian_2015, 10.2514/6.2005-6087}].

Another important application of nonlinear estimation is orbit determination [\citen{schutz2004statistical}], for which several advanced filter variants have been developed to improve upon classical approaches [\citen{servadio2020recursive, servadio2021differential, servadio2022maximum}].

In this work, we combine these two applications of nonlinear estimation. Specifically, a UKF is designed to estimate the absolute state of a slave spacecraft using only measurements of the master spacecraft's absolute position (absolute range, azimuth and elevation) and the relative measurements between the two (relative range and range rate). The filter exploits full nonlinear two-body dynamics with $J_2$ perturbation for both satellites, without any linearization of the relative state. The simulation environment integrates full constellation dynamics in which a master satellite communicates with ground stations, while slave satellites estimate their position relative to their assigned master. Building on this framework, a Monte Carlo campaign of 1000 samples is conducted to assess the UKF performance in estimating both the master and slave absolute states.

The rest of this paper is organised as follows: \autoref{sec:problem} presents the case study of a 40-spacecraft constellation. \autoref{sec:method} describes the methodology, presenting the master-slave selection strategy, UKF model and numerical simulation setup. The results are discussed in \autoref{sec:results}. \autoref{sec:conclusion} concludes the paper.

\section{Problem Statement}
\label{sec:problem}

In cislunar space, the asymmetry of the gravitational potential allows for absolute orbit determination using only relative measurements. However, this is not the case in Earth orbit: the geopotential, even when augmented with the $J_2$ perturbation, retains an axial symmetry about the Earth's polar axis. \autoref{eq:j2} illustrates this effect by computing over a two-dimensional grid in the $xz$ plane of the Earth-Centered Inertial (ECI) frame. At each grid point, the total gravitational acceleration is evaluated. To isolate and visualize the effect of $J_2$ alone, the two-body acceleration is subtracted, and the resulting perturbation field is normalized and displayed as a vector field.

This symmetry is sufficient to prevent observability of the absolute state from relative measurements alone. As a consequence, absolute measurements are required for unambiguous orbit determination. 

\begin{figure}[h!]
    \centering
    \includegraphics[width=0.99\linewidth]{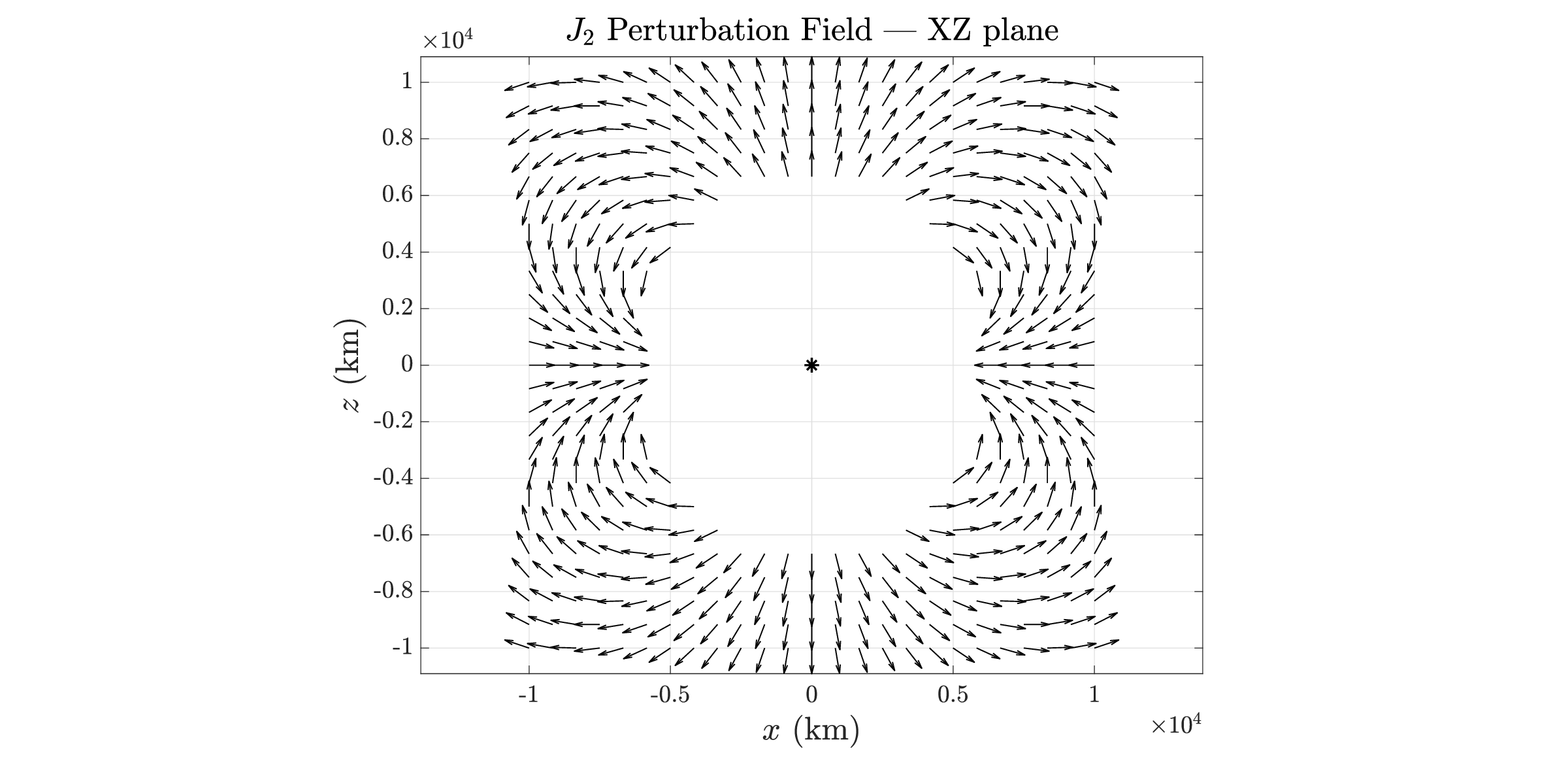}
    \caption{$J_2$ perturbation vector field in the $xz$ plane.}
    \label{fig:J2}
\end{figure}

In this paper, we examine the UKF for absolute and relative navigation in a satellite constellation. We use a 40-satellite constellation as a case study. The satellites are distributed in multiple orbits at two different values of semi-major axis $a$, with different plane inclination $i$ and Right Ascension of the Ascending Node (RAAN) $\Omega$. The values of the orbital parameters of the orbital planes of the constellation are reported in \autoref{tab:constant}.

\begin{table}[h!]
    \centering
    \caption{Orbital parameters of the constellation.}
    \label{tab:constant}
    \begin{tabular}{llll}
    \toprule
    \textbf{Orbital Parameter} & \textbf{Symbol} & \textbf{Value} & \makecell[l]{\textbf{Unit of measure}} \\
    \midrule
    Semi-major axes & \makecell[l]{$a_1$ \\ $a_2$} & \makecell[l]{$8413$ \\ $9413$} & km \\
    \midrule
    Eccentricity of orbits & $e$ & $0.00013$ & - \\
    \midrule
    Inclinations & \makecell[l]{$i_1$ \\ $i_2$ \\ $i_3$ \\ $i_4$} & \makecell[l]{$0$ \\ $45$ \\ $90$ \\ $135$} & ° \\
    \midrule
    Right Ascension of the Ascending Node (RAAN) & \makecell[l]{$\Omega_1$ \\ $\Omega_2$} & \makecell[l]{$0$ \\ $90$} & ° \\
    \midrule
    Argument of perigee & $\omega$ & $98.9994$ & ° \\
    \bottomrule
    \end{tabular}
\end{table}

In this constellation, some satellites will be considered masters, while the other will act as slave satellites. We assume that the master satellites' absolute state with respect to the Earth centre is measured from ground stations, while slave satellites measure their position relative to their assigned master in order to estimate their own absolute state. The objective of this study is to assess UKF performance for the proposed constellation navigation architecture. The UKF is applied to both masters and slaves, with absolute and relative navigation, respectively,  considering different models for measurement. 

\section{Methodology}
\label{sec:method}

This section discusses the methodology and the mathematical models adopted in this paper, covering the strategy for the selection of the master satellites, the Unscented Kalman Filter equations, the spacecraft dynamics and the measurement model.

\subsection{Master Selection}

Among all the satellites, a subset is selected to be the masters. The primary selection criterion is to maximize the number of slave satellites continuously in line-of-sight (LOS) with each master. Over a simulation spanning two orbital periods, the number of satellites maintaining continuous LOS with each candidate master is evaluated. The first master is chosen as the satellite with the highest average number of other satellites in LOS during the simulation. Subsequent masters are then selected iteratively as those that maintain LOS with the largest number of remaining unassigned slaves, until all satellites are associated with at least one master. 

More formally, let the constellation be composed of the set of satellites
\[
\mathcal{S} = \{1,2,\dots,N\},
\]
where each element identifies a satellite in the constellation (in our case $N=40$. Let the discrete simulation time set be $\mathcal{T} = \{t_0,t_1,\dots,t_f\}$

For each satellite \(i \in \mathcal{S}\) and for each time instant \(t_k \in \mathcal{T}\), define the visibility set
\[
\mathcal{V}_i(t_k) \subseteq \mathcal{S},
\]
such that
\[
j \in \mathcal{V}_i(t_k)
\]
if and only if satellite \(j\) is in line-of-sight (LOS) with satellite \(i\) at time \(t_k\).

The set of satellites continuously in LOS with satellite \(i\) over the entire simulation interval is obtained recursively.  
First, initialize
\[
\mathcal{L}_i(t_0)=\mathcal{S}.
\]

Then, for every subsequent time instant \(t_k\),
\[
\mathcal{L}_i(t_k)
=
\mathcal{L}_i(t_{k-1})
\cap
\mathcal{V}_i(t_k).
\]

Equivalently, after the final simulation time \(t_f\),
\[
\mathcal{L}_i(t_f)
=
\bigcap_{t_k \in \mathcal{T}}
\mathcal{V}_i(t_k).
\]

Therefore, the set \(\mathcal{L}_i(t_f)\) contains only the satellites that remain continuously in LOS with satellite \(i\) during the entire simulation interval.

For each satellite \(i\), the number of visible satellites at time \(t_k\) is
\[
n_i(t_k)=|\mathcal{V}_i(t_k)|,
\]
where \(|\cdot|\) denotes the cardinality of a set.  
The corresponding mean visibility value is defined as
\[
\bar{n}_i
=
\frac{1}{|\mathcal{T}|}
\sum_{t_k\in\mathcal{T}}
n_i(t_k).
\]

The master satellite selection is then performed through an iterative procedure. First, define the set of selected masters $\mathcal{M}=\varnothing$ and the set of candidate satellites $\mathcal{P}=\mathcal{S}$.

At each iteration, the new master satellite is selected as the one with the largest average number of satellites in LOS:
\[
m_j
=
\arg\max_{i\in\mathcal{P}}
\bar{n}_i.
\]

The selected master is added to the master set:
\[
\mathcal{M}
\leftarrow
\mathcal{M}\cup\{m_j\},
\]
while the candidate set is updated by removing both the selected master and all satellites continuously connected to it:
\[
\mathcal{P}
\leftarrow
\mathcal{P}
\setminus
\left(
\{m_j\}
\cup
\mathcal{L}_{m_j}(t_f)
\right).
\]

The procedure is repeated until
\[
\mathcal{P}=\varnothing.
\]

At convergence, the set
\[
\mathcal{M}
=
\{m_1,m_2,\dots,m_K\}
\]
contains the selected master satellites for the constellation. The procedure is summarised in algorithm \autoref{alg:master_selection}.

\begin{algorithm}[h!]
\caption{Master satellite selection based on continuous LOS visibility}
\label{alg:master_selection}

\begin{algorithmic}[1]

\State Define the satellite set
\[
\mathcal{S}=\{1,2,\dots,N\}
\]

\State Define the time set
\[
\mathcal{T}=\{t_0,t_1,\dots,t_f\}
\]

\For{$i \in \mathcal{S}$}

    \State Initialize
    \[
    \mathcal{L}_i(t_0)\gets\mathcal{S}
    \]

    \For{$t_k \in \mathcal{T}$}
        \State Compute the visibility set
        \[
        \mathcal{V}_i(t_k)
        =
        \{j\in\mathcal{S}\;|\; j \text{ is in LOS with } i \text{ at } t_k\}
        \]

        \State Update the continuous LOS set
        \[
        \mathcal{L}_i(t_k)
        \gets
        \mathcal{L}_i(t_{k-1})
        \cap
        \mathcal{V}_i(t_k)
        \]

        \State Compute
        \[
        n_i(t_k)=|\mathcal{V}_i(t_k)|
        \]

    \EndFor

    \State Compute the mean visibility number
    \[
    \bar{n}_i
    =
    \frac{1}{|\mathcal{T}|}
    \sum_{t_k\in\mathcal{T}}
    n_i(t_k)
    \]

\EndFor

\State Initialize
\[
\mathcal{M}\gets\varnothing,
\qquad
\mathcal{P}\gets\mathcal{S}
\]

\While{$\mathcal{P}\neq\varnothing$}

    \State Select
    \[
    m_j
    =
    \arg\max_{i\in\mathcal{P}}
    \bar{n}_i
    \]

    \State Update the master set
    \[
    \mathcal{M}
    \gets
    \mathcal{M}\cup\{m_j\}
    \]

    \State Remove covered satellites
    \[
    \mathcal{P}
    \gets
    \mathcal{P}
    \setminus
    \left(
    \{m_j\}
    \cup
    \mathcal{L}_{m_j}(t_f)
    \right)
    \]

\EndWhile

\State \Return $\mathcal{M}$

\end{algorithmic}
\end{algorithm}

\begin{table}[h!]
    \centering
    \caption{List of masters and their slaves}
    \label{tab:master_slaves}
    \begin{tabular}{c l c}
    \toprule
    Master ID & ID of slaves & Number of slaves \\
    \midrule
     7  & [1, 2, 3, 6, 8, 11, 12, 13, 17] & 9 \\
     9  & [3, 4, 5, 8, 10, 13, 14, 15, 19] & 9 \\
     16 & [6, 11, 12, 17, 38] & 5 \\
     18 & [8, 12, 13, 14, 17, 19, 40] & 7 \\
     20 & [10, 14, 15, 19] & 4 \\
     21 & [1, 22, 25, 26, 27, 30, 31, 32, 36] & 9 \\
     23 & [3, 22, 24, 27, 28, 29, 32, 33, 34, 38] & 10 \\
     37 & [22, 26, 27, 28, 31, 32, 33, 36, 38] & 9 \\
     39 & [17, 24, 28, 29, 30, 33, 34, 35, 38, 40] & 10 \\
    \bottomrule
    \end{tabular}
\end{table}

Note that this is a preliminary selection approach, and further optimization is left for future work. The satellite IDs are assigned following the ordering of the constellation: the spacecraft with ID 1 is the first satellite on the first orbital plane at $\theta = 0^{\circ}$, and so on sequentially. A summary of the selected masters and their corresponding slaves is reported in \autoref{tab:master_slaves}. On average, each slave satellite is observed by 2.29 masters, with a standard deviation of 0.86. This indicates that a significant portion of the slave satellites have line-of-sight with more than one master simultaneously, which motivates the integration of a consensus-based update term into the UKF framework to exploit the redundant information available from multiple masters.

\begin{figure}[h!]
\centering
\begin{subfigure}{0.48\linewidth}
    \centering
    \includegraphics[width=0.99\linewidth]{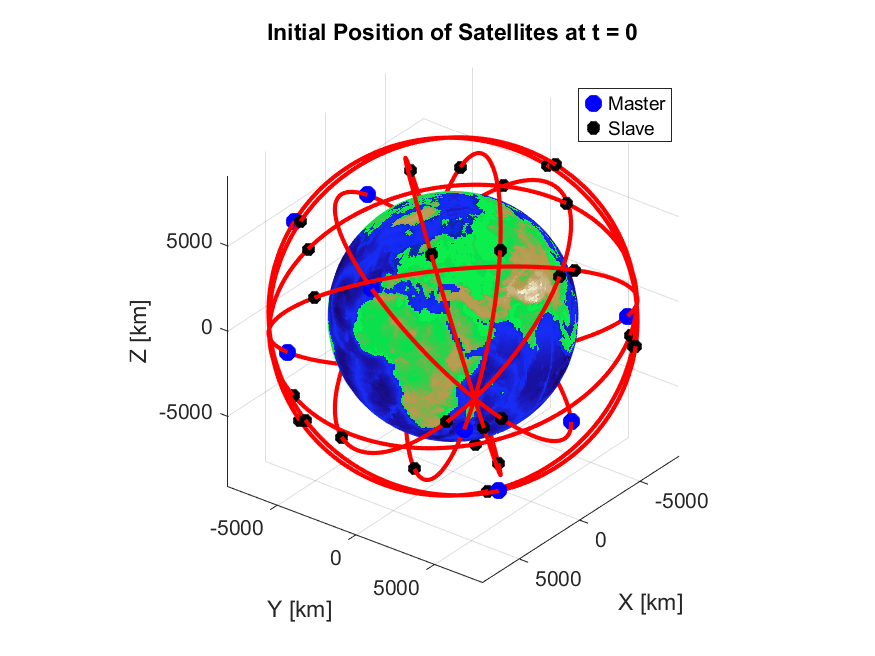}
    \caption{Initial position and orbits of the satellite in the constellation.}
    \label{fig:constellation}
    \end{subfigure}
\hspace{0.02\linewidth}
\begin{subfigure}{0.48\linewidth}
    \centering
    \includegraphics[width=0.99\linewidth]{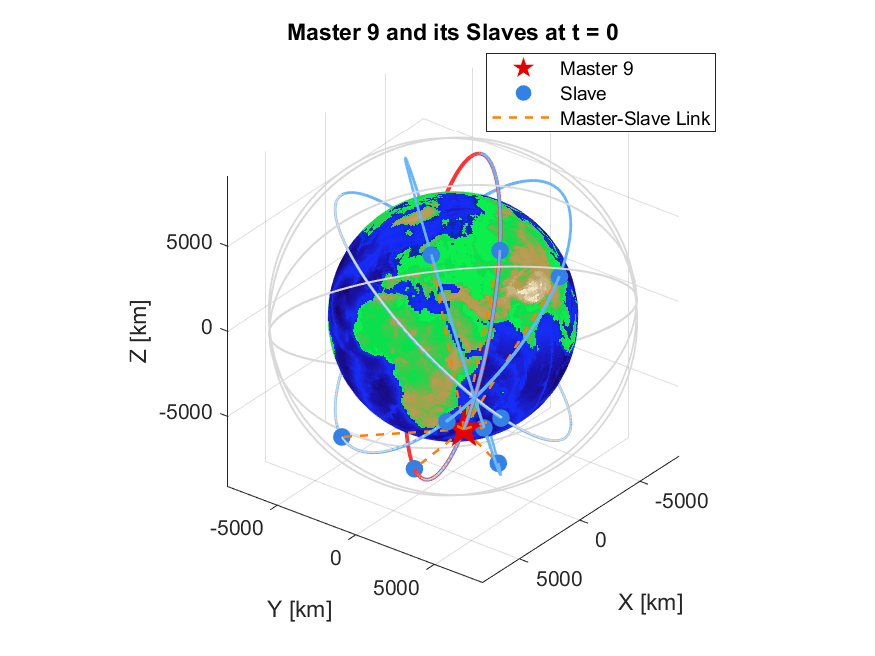}
    \caption{Detail of master 9 and its slaves with links between them.}
    \label{fig:master9}
    \end{subfigure}
\caption{Schematic representation of the constellation.}
\end{figure}

A visual representation of the problem is given in \autoref{fig:constellation}, where the initial condition of all satellites and their orbits are reported at the initial time of the simulation. In \autoref{fig:master9}, the details of slave 9 and its slave are reported

\subsection{Unscented Kalman Filter}

For nonlinear systems, such as two-body dynamics, the Unscented Kalman Filter (UKF) offers an alternative to the Extended Kalman Filter (EKF) with superior performance. The UKF employs a deterministic sampling approach in which the state distribution is approximated by a Gaussian Random Variable (GRV), and the GRV is approximated by a minimal set of carefully chosen sample points, called sigma points. These points capture the true mean and covariance of the system and, when propagated through the true nonlinear system, capture the a posteriori mean and covariance more accurately than the EKF  [\citen{WanVanDerMerwe2001UKF, 882463}]. 

The UKF uses the \textit{unscented transformation}, which is a method for calculating the statistics of a random variable which undergoes a nonlinear transformation. Consider propagating a random variable $x$ (dimension $L$) through a nonlinear function, $y = f(x)$. Assume $x$ has mean $\bar{x}$ and covariance $P_x$. To calculate the statistics of $y$, form a matrix $\mathcal{X}$ of $2L+1$ sigma vectors $\chi_i$ according to the following:
\begin{align}
\chi_0 &= \bar{x} \label{eq:ut_sigma0} \\[4pt]
\chi_i &= \bar{x} + \left( \sqrt{(L+\lambda) P_x} \right)_i,
\qquad i = 1, \ldots, L \label{eq:ut_sigma_pos} \\[4pt]
\chi_i &= \bar{x} - \left( \sqrt{(L+\lambda) P_x} \right)_{i-L},
\qquad i = L+1, \ldots, 2L .
\label{eq:ut_sigma_neg}
\end{align}
where $\lambda = \alpha^2 (L + \kappa) - L$ is a scaling parameter. The constant $\alpha$ determines the spread of the sigma points around $\bar{x}$ and is usually set to a small positive value (e.g., $10^{-4} \le \alpha \le 1$). The constant $\kappa$ is a secondary scaling parameter which is usually set to $0$ or $3-L$, and $\beta$ is used to incorporate prior knowledge of the distribution of $x$ (for Gaussian distributions, $\beta = 2$ is optimal).

The quantity $\left( \sqrt{(L+\lambda) P_x} \right)_i$ is the $i$th column of the matrix square root (e.g., lower triangular Cholesky factorisation). These sigma vectors are propagated through the nonlinear function
\begin{equation}
\mathcal{Y}_i = f(\chi_i), \qquad i = 0, \ldots, 2L ,
\label{eq:ut_propagation}
\end{equation}
and the mean and covariance for $y$ are approximated using a weighted sample mean and covariance of the posterior sigma points,
\begin{align}
\bar{y} &\approx \sum_{i=0}^{2L} W_i^{(m)} \mathcal{Y}_i ,
\label{eq:ut_mean} \\[6pt]
P_y &\approx \sum_{i=0}^{2L} W_i^{(c)}
\left( \mathcal{Y}_i - \bar{y} \right)
\left( \mathcal{Y}_i - \bar{y} \right)^{T} .
\label{eq:ut_cov}
\end{align}

with the weights $W_i$ being:

\begin{equation}
\label{eq:weigths}
\begin{aligned}
W_0^{(m)} &= \frac{\lambda}{L+\lambda}, \\
W_0^{(c)} &= \frac{\lambda}{L+\lambda} + (1-\alpha^2+\beta), \\
W_i^{(m)} &= W_i^{(c)} = \frac{1}{2(L+\lambda)},
\qquad i = 1,\ldots,2L .
\end{aligned}
\end{equation}

The UKF is just the straightforward extension of the unscented transformation to the recursive estimation. 

The UKF is obtained by applying the unscented transformation recursively to the state estimation problem. Consider the nonlinear discrete-time system

\begin{align}
x_k &= F(x_{k-1},u_{k-1}) + v_{k-1}, \\
y_k &= H(x_k) + n_k ,
\end{align}

where $v_k$ and $n_k$ are zero-mean process and measurement noise with covariance matrices $\mathbf{R}^{v}$ and $\mathbf{R}^{n}$, respectively.

Starting from the a posteriori state estimate $\hat{x}_{k-1}$ and covariance matrix $\mathbf{P}_{k-1}$, a set of $2L+1$ sigma points is generated according to \autoref{eq:ut_sigma0}--\ref{eq:ut_sigma_neg}. Equivalently, the sigma-point matrix can be written as
\begin{equation}
\mathcal{X}_{k-1} =
\left[
\hat{x}_{k-1}\;\;
\hat{x}_{k-1}+\gamma\sqrt{\mathbf{P}_{k-1}}\;\;
\hat{x}_{k-1}-\gamma\sqrt{\mathbf{P}_{k-1}}
\right],
\end{equation}

where $\gamma=\sqrt{L+\lambda}$.

During the prediction step, the sigma points are propagated through the nonlinear dynamics,

\begin{equation}
\mathcal{X}_{k|k-1}
=
F\!\left[\mathcal{X}_{k-1},u_{k-1}\right].
\end{equation}

The predicted state mean and covariance are then obtained as

\begin{align}
\hat{x}_k^{-}
&=
\sum_{i=0}^{2L}
W_i^{(m)}
\mathcal{X}_{i,k|k-1},
\\[4pt]
\mathbf{P}_k^{-}
&=
\sum_{i=0}^{2L}
W_i^{(c)}
\left(
\mathcal{X}_{i,k|k-1}
-
\hat{x}_k^{-}
\right)
\left(
\mathcal{X}_{i,k|k-1}
-
\hat{x}_k^{-}
\right)^T
+
\mathbf{R}^{v}.
\end{align}

The predicted sigma points are subsequently mapped into the measurement space through the measurement model,

\begin{equation}
\mathcal{Y}_{k|k-1}
=
H\!\left[\mathcal{X}_{k|k-1}\right],
\end{equation}

from which the predicted measurement is computed as

\begin{equation}
\hat{y}_k^{-}
=
\sum_{i=0}^{2L}
W_i^{(m)}
\mathcal{Y}_{i,k|k-1}.
\end{equation}

The innovation covariance and the state--measurement cross-covariance are given by

\begin{align}
\mathbf{P}_{y_k y_k}
&=
\sum_{i=0}^{2L}
W_i^{(c)}
\left(
\mathcal{Y}_{i,k|k-1}
-
\hat{y}_k^{-}
\right)
\left(
\mathcal{Y}_{i,k|k-1}
-
\hat{y}_k^{-}
\right)^T
+
\mathbf{R}^{n},
\\[4pt]
\mathbf{P}_{x_k y_k}
&=
\sum_{i=0}^{2L}
W_i^{(c)}
\left(
\mathcal{X}_{i,k|k-1}
-
\hat{x}_k^{-}
\right)
\left(
\mathcal{Y}_{i,k|k-1}
-
\hat{y}_k^{-}
\right)^T .
\end{align}

The Kalman gain is therefore

\begin{equation}
\mathbf{K}_k
=
\mathbf{P}_{x_k y_k}
\mathbf{P}_{y_k y_k}^{-1},
\end{equation}

and the measurement update is performed according to

\begin{align}
\hat{x}_k
&=
\hat{x}_k^{-}
+
\mathbf{K}_k
\left(
y_k-\hat{y}_k^{-}
\right),
\\[4pt]
\mathbf{P}_k
&=
\mathbf{P}_k^{-}
-
\mathbf{K}_k
\mathbf{P}_{y_k y_k}
\mathbf{K}_k^T .
\end{align}

The resulting algorithm corresponds to the additive-noise UKF formulation employed in this work. The more general non-additive formulation can be found in [\citen{WanVanDerMerwe2001UKF, 882463}].

\subsection{Spacecraft Dynamics}

The spacecraft dynamics are governed by the perturbed equations of motion, which extend the two-body problem by including the effect of the Earth's oblateness through the $J_2$ perturbation:

\begin{equation}
    \ddot{\mathbf{r}} = -\frac{\mu}{r^3}\mathbf{r} + \mathbf{a}_{J_2} + \mathbf{w}
    \label{eq:eom}
\end{equation}

where $\mathbf{r} = [x, y, z]^T \in \mathbb{R}^3$ is the position vector expressed in the Earth-Centered Inertial (ECI) frame, $r = \|\mathbf{r}\|$ is its magnitude, $\mu = 3.986 \times 10^5$ km$^3$/s$^2$ is the Earth's gravitational parameter, and $\mathbf{w}$ is a zero-mean white Gaussian process noise accounting for residual unmodelled accelerations.

The $J_2$ perturbation acceleration $\mathbf{a}_{J_2}$ arises from the non-spherical distribution of the Earth's mass, specifically the oblateness caused by the equatorial bulge. In the ECI frame, it is expressed as:

\begin{equation}
    \mathbf{a}_{J_2} = \frac{3}{2} \frac{\mu J_2 R_E^2}{r^5}
    \begin{bmatrix}
        x \left(5\dfrac{z^2}{r^2} - 1\right) \\[10pt]
        y \left(5\dfrac{z^2}{r^2} - 1\right) \\[10pt]
        z \left(5\dfrac{z^2}{r^2} - 3\right)
    \end{bmatrix}
    \label{eq:j2}
\end{equation}

where $J_2 = 1.08263 \times 10^{-3}$ is the second zonal harmonic coefficient of the Earth's gravitational potential, and $R_E = 6378.137$ km is the Earth's equatorial radius.

The state vector $\mathbf{x}_{S/C} \in \mathbb{R}^6$ of a single spacecraft is:

\begin{equation}
    \mathbf{x}_{S/C} = \begin{bmatrix} \mathbf{r} \\ \mathbf{v} \end{bmatrix} =
    \begin{bmatrix} x \\ y \\ z \\ v_x \\ v_y \\ v_z \end{bmatrix} 
    \label{eq:state}
\end{equation}

The equations of motion \eqref{eq:eom} are applied independently to both spacecraft during numerical propagation. A Runge-Kutta 4(5) variable-step integrator is used for numerical propagation of the equations of motion.

\subsection{Measurement Model}

The measurement models are different between the absolute (master) and relative (slave) cases. For the master estimation range, azimuth and elevation are considered, while for the slave range, range rate is used. Subscript M refers to Master, S to Slave.
\begin{itemize}
    \item Master absolute measurement 

        \begin{itemize}
            \item Range $\rho$ 
                \begin{equation}
                    \rho_M = \lVert \mathbf{r}_M\rVert + \nu_1
                \end{equation}
            \item Azimuth angle $\phi \in [0, 2\pi]$ 
                \begin{equation}
                    \phi_M = \arctan \left( \frac{y_M} {x_{M}} \right) + \nu_2
                \end{equation}
            \item Elevation angle $\theta \in [0, \pi]$
                \begin{equation}
                    \theta_M = \arctan \left( \frac{z_{M}}{\sqrt{x_{M}^2+y_{M}^2}} \right) + \nu_3
                \end{equation}
        \end{itemize}
    \item Slave relative measurement 

    \begin{itemize}
        \item Range (relative) $\rho_ {rel}$
            \begin{equation}
                \rho_{rel} = \lVert \mathbf{r}_{rel} \rVert + \nu_4
            \end{equation}
        \item Range rate (relative) $\dot{\rho}_ {rel}$
            \begin{equation}
                \dot{\rho}_ {rel} = \frac{d \rho_ {rel}}{dt} = \frac{\mathbf{r}_{rel}^T \, \mathbf{v}_{rel}}{\lVert \mathbf{r}_{rel} \rVert} + \nu_5
            \end{equation}
    \end{itemize}

    where $\mathbf{r}_{rel}=\mathbf{r}_S - \mathbf{r}_M$, $\mathbf{v}_{rel}=\mathbf{v}_S - \mathbf{v}_M$ and $\nu_i$, $i \in (1, ..., 5)$, are white measurement noise. 
    
\end{itemize}

\subsection{Numerical Simulation Setup}

For the numerical simulation we assume a time span of two orbital periods, during which 24 absolute measurements of the master's state are collected per orbit. Between consecutive absolute measurements, 6 relative measurements are taken between each slave and its master.

The augmented state $\mathbf{x} \in \mathbb{R}^{12}$, which is estimated through the UKF, is composed of both the master ($M$) and the slave ($S$) absolute position and velocity, as follows:

\begin{equation}
    \mathbf{x} = \begin{bmatrix} \mathbf{r}_M \\ \mathbf{v}_M \\ \mathbf{r}_S \\ \mathbf{v}_S \end{bmatrix} 
    \label{eq:joint_state}
\end{equation}

Therefore the initial probability density function of the state is given by $\mathbf{x}(t_0) = \mathcal{N}(\mathbf{x}_0, \mathbf{P}_0)$, where $\mathbf{x}_0$ is the initial state and $\mathbf{P}_0$ is the state initial covariance, given by: 

\[
\mathbf{P}_0 = \begin{bmatrix}
    \mathbf{P}_0^M & \mathbf{0}_{6 \times 6} \\
    \mathbf{0}_{6 \times 6} & \mathbf{P}_0^S
\end{bmatrix}
\]

where $\mathbf{P}_0^M$ and $\mathbf{P}_0^S$ are the covariance matrices of the master and the slave, which, for the sake of simplicity, are assumed to be equal: 

\[
    \mathbf{P}_0^M = \mathbf{P}_0^S = \mathrm{diag}
    \begin{bmatrix}
\sigma_{\mathbf{r}}^2 & \sigma_{\mathbf{r}}^2 & \sigma_{\mathbf{r}}^2 &
\sigma_{\mathbf{v}}^2 & \sigma_{\mathbf{v}}^2 & \sigma_{\mathbf{v}}^2 
\end{bmatrix}
\]

The measurement noise matrices vary with the measurement model. For the absolute measurement (range, azimuth and elevation), we have: 

\[
\mathbf{R}^n_{abs} = \mathrm{diag}
    \begin{bmatrix}
\sigma_{{\rho}_{abs}}^2 & \sigma_{{\varphi}}^2 & \sigma_{{\psi}}^2 
\end{bmatrix}
\]

while for the relative measurement (range and range rate), we have:

\[
\mathbf{R}^n_{rel} = \mathrm{diag}
    \begin{bmatrix}
\sigma_{{\rho}_{rel}}^2 & \sigma_{{\dot{\rho}}}^2 
\end{bmatrix}
\]

During the simulation, at each time step, depending on the type of measurement that the filter receives, it changes the measurement model and successively performs the update step.  

The process noise matrix is as follows:

\[
\mathbf{R}^v = \begin{bmatrix}
    \mathbf{R}_M^v & \mathbf{0}_{6 \times 6} \\
    \mathbf{0}_{6 \times 6} & \mathbf{R}_S^v
\end{bmatrix}
\]

where $\mathbf{R}_M^v$ and $\mathbf{R}_S^v$ are equal to [\citen{bar2001estimation}]: 

\[
\mathbf{R}^v_M = \mathbf{R}^v_S  = \sigma_{a}^2  \begin{bmatrix}
\frac{dt^4}{4} \mathbf{I}_{3 \times 3} & \frac{dt^3}{2} \mathbf{I}_{3 \times 3} \\
\frac{dt^3}{2} \mathbf{I}_{3 \times 3} & dt^2 \mathbf{I}_{3 \times 3}
\end{bmatrix}
\]

where $dt$ is the time interval between two different step of the filter. 

\begin{table}[h!]
\centering
\caption{Standard deviations}
\label{tab:std}
\begin{tabular}{llll}
\toprule
\textbf{Name} & \textbf{Symbol} & \textbf{Value} & \textbf{Unit} \\
\midrule
Position standard deviation & $\sigma_{\mathbf{r}}$ & $5 \cdot10^{0}$ & km \\
Velocity standard deviation & $\sigma_{\mathbf{v}}$ & $5 \cdot10^{-3}$ & km/s \\
Measurement noise - range (absolute) & $\sigma_{{\rho}_{abs}}$ & $5\cdot10^{-1}$ & km \\
Measurement noise - azimuth (absolute) & $\sigma_{{\phi}}$ & $5\cdot10^{-2}$ & deg \\
Measurement noise - elevation (absolute) & $\sigma_{{\theta}}$ & $5\cdot10^{-2}$ & deg \\
Measurement noise - range (relative) & $\sigma_{{\rho}_{rel}}$ & $5\cdot10^{-1}$ & km \\
Measurement noise - range rate (relative) & $\sigma_{\dot{\rho}}$ & $5\cdot10^{-3}$ & km/s \\
Process noise & $\sigma_a$ & $1\cdot10^{-9}$ & km/s$^2$ \\
\bottomrule
\end{tabular}
\end{table}

The numerical values selected for the standard deviation of the covariance and noise matrices are summarized in \autoref{tab:std}.

\section{Numerical Results}
\label{sec:results}

Following the approach described above, we use a numerical Monte Carlo simulation with 1000 samples to investigate the behaviour of the filter in this specific case study. For each test run, the true initial condition is chosen randomly according to the initial probability density function of the state. 

For simplicity and computational efficiency, this simulation focuses on a single master–slave pair (master ID: 9, slave ID: 10).

The initial conditions for the master (satellite 9) and slave (satellite 10) spacecraft 
are reported in Table~\ref{tab:ic}. The state vector is expressed in the Earth-Centered 
Inertial (ECI) frame, with positions in km and velocities in km/s.

\begin{table}[h!]
    \centering
    \caption{Initial conditions for master (ID 9) and slave (ID 10) spacecraft.}
    \label{tab:ic}
    \begin{tabular}{lcccccc}
        \toprule
        & $x$ [km] & $y$ [km] & $z$ [km] & $v_x$ [km/s] & $v_y$ [km/s] & $v_z$ [km/s] \\
        \midrule
        \textbf{Master (ID 9)}  &  6144.3 &  5425.3 & -1897.2 & -0.1000 &  2.4000 & 6.5000 \\
        \textbf{Slave (ID 10)}  &  2250.9 &  4741.9 &  6573.7 & -4.7000 & -3.2000 & 3.9000 \\
        \bottomrule
    \end{tabular}
\end{table}

The initial state uncertainty is modelled as a zero-mean Gaussian distribution with covariance matrix $P_0$, assumed equal for both master and slave, as discussed in the previous section.

\begin{figure}[h!]
    \centering
    \includegraphics[width=0.99\linewidth]{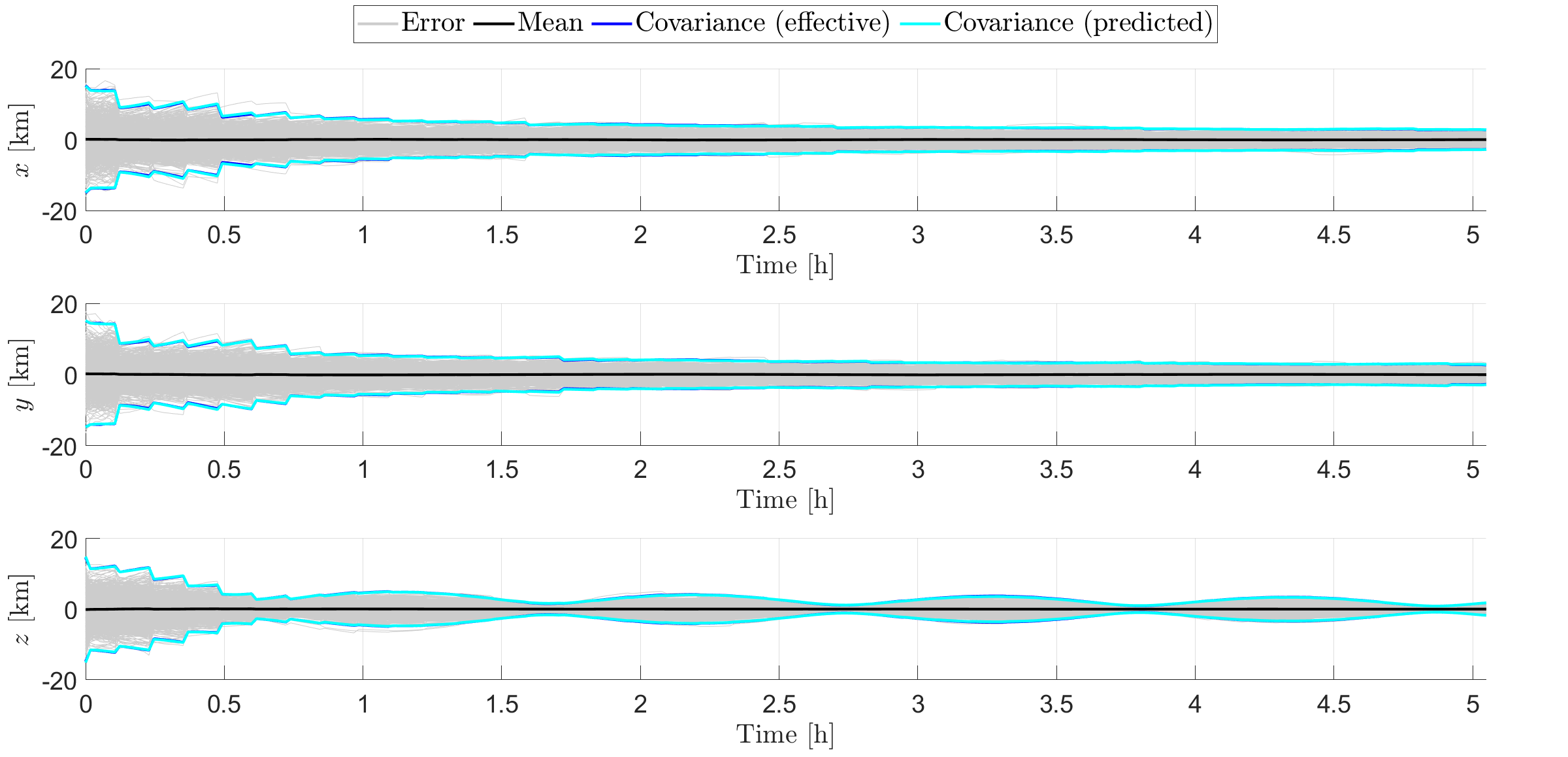}
    \caption{Monte Carlo analysis master absolute position with 1000 runs. Runtime of 2 orbits with 24 absolute position measurements per orbit.}
    \label{fig:master_pos}
\end{figure}

\begin{figure}[h!]
    \centering
    \includegraphics[width=0.99\linewidth]{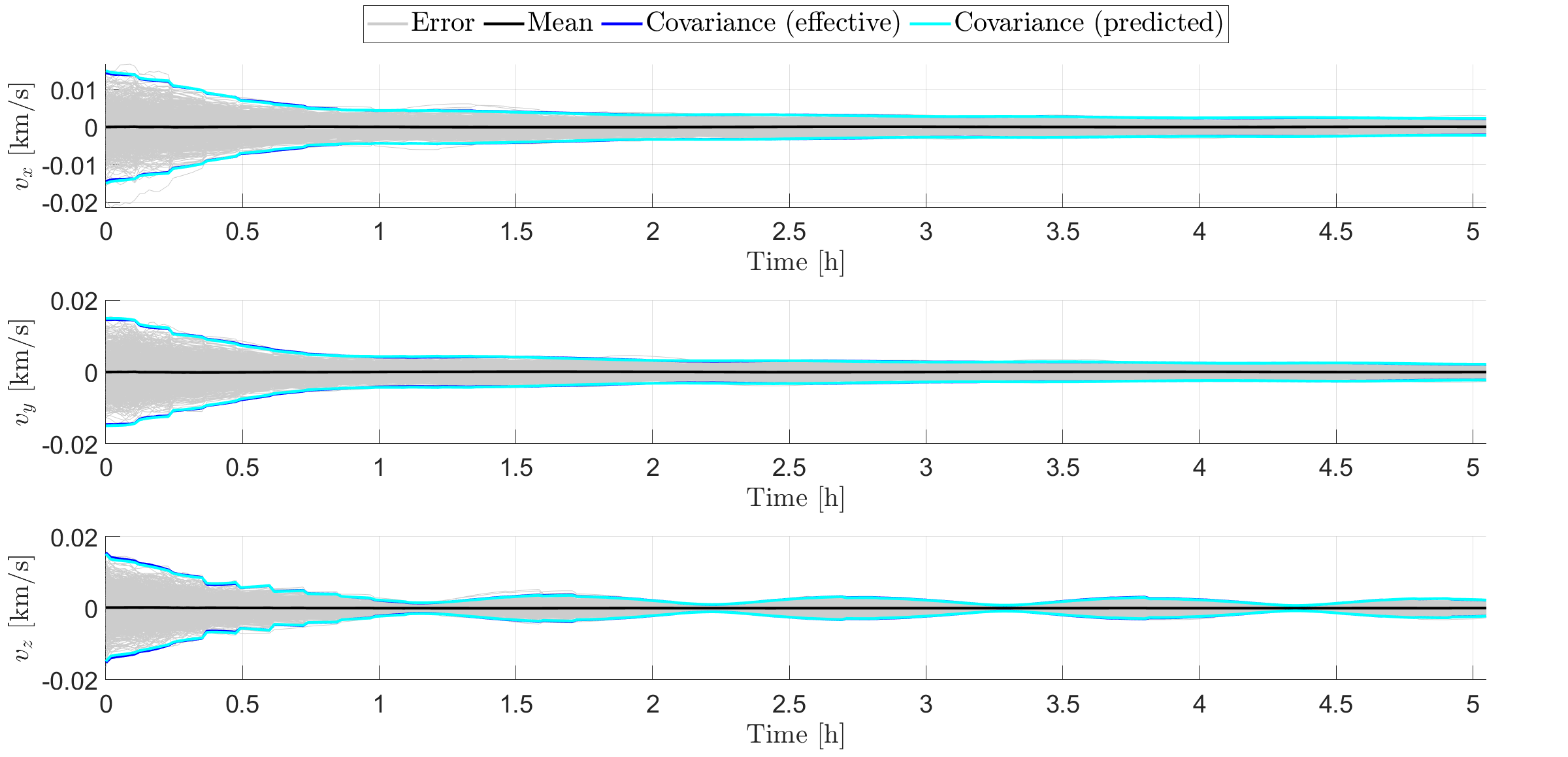}
    \caption{Monte Carlo analysis of the master absolute velocity with 1000 runs. Runtime of 2 orbits with 24 absolute position measurements per orbit.}
    \label{fig:master_vel}
\end{figure}

\autoref{fig:master_pos} and \ref{fig:master_vel} show the result for the position and the velocity of the master along the three axes. The grey lines represent the estimation error for each individual run; the black line is the mean error across all runs. The cyan line (predicted) represents the standard deviation of the estimation error as predicted by the filter, expressed as $3 \sigma$, while the blue line (effective) represents the actual standard deviation of the error calculated directly from the Monte Carlo samples, displayed again as $3 \sigma$. The match between the blue and the cyan lines indicates the consistency of the filter. 

\begin{figure}[h!]
    \centering
    \includegraphics[width=0.99\linewidth]{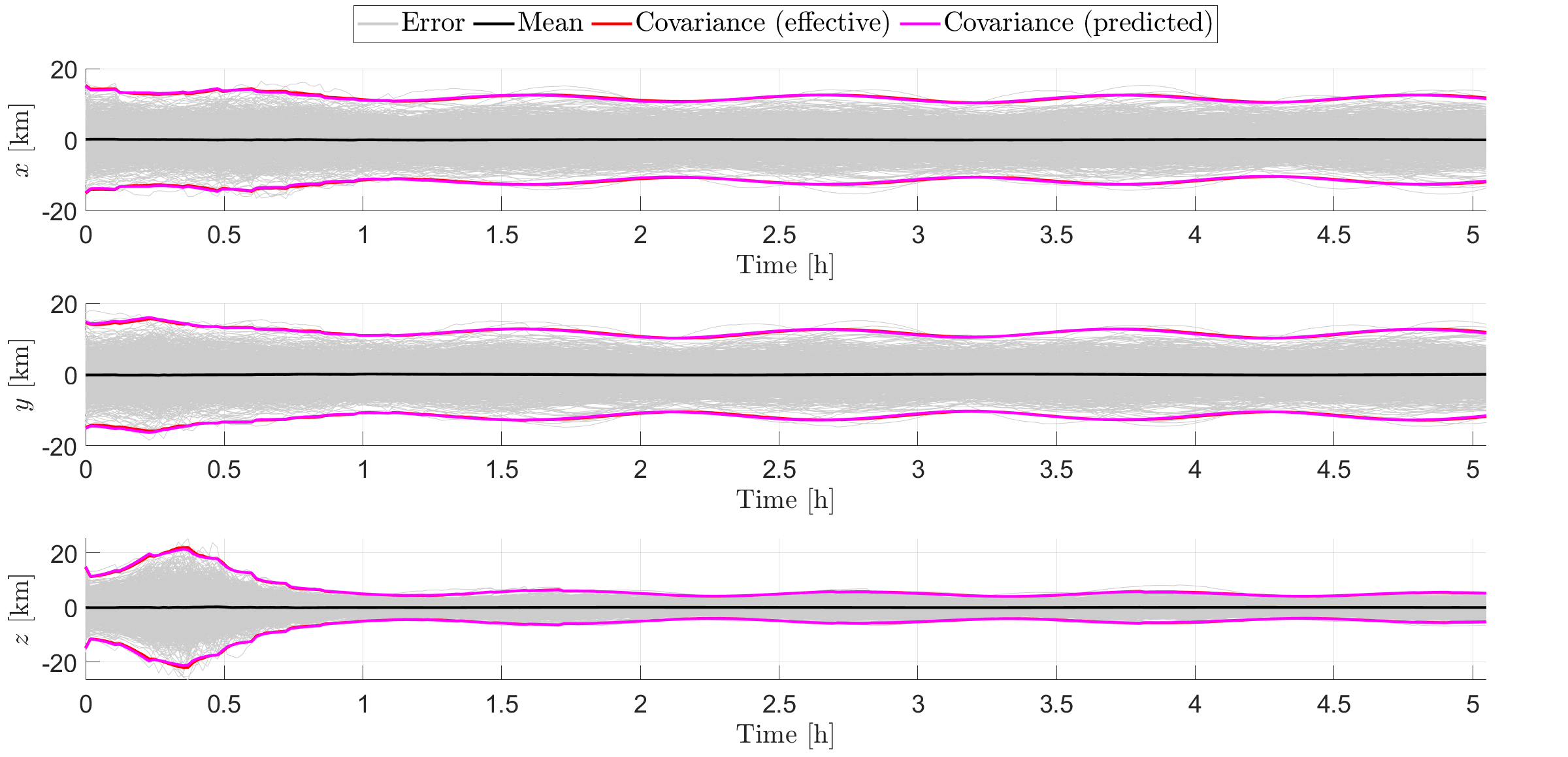}
    \caption{Monte Carlo analysis slave absolute position with 1000 runs. Run time of 2 orbits with 6 relative range and range rate measurements between two master absolute measurements.}
    \label{fig:slave_pos}
\end{figure}

\begin{figure}[h!]
    \centering
    \includegraphics[width=0.99\linewidth]{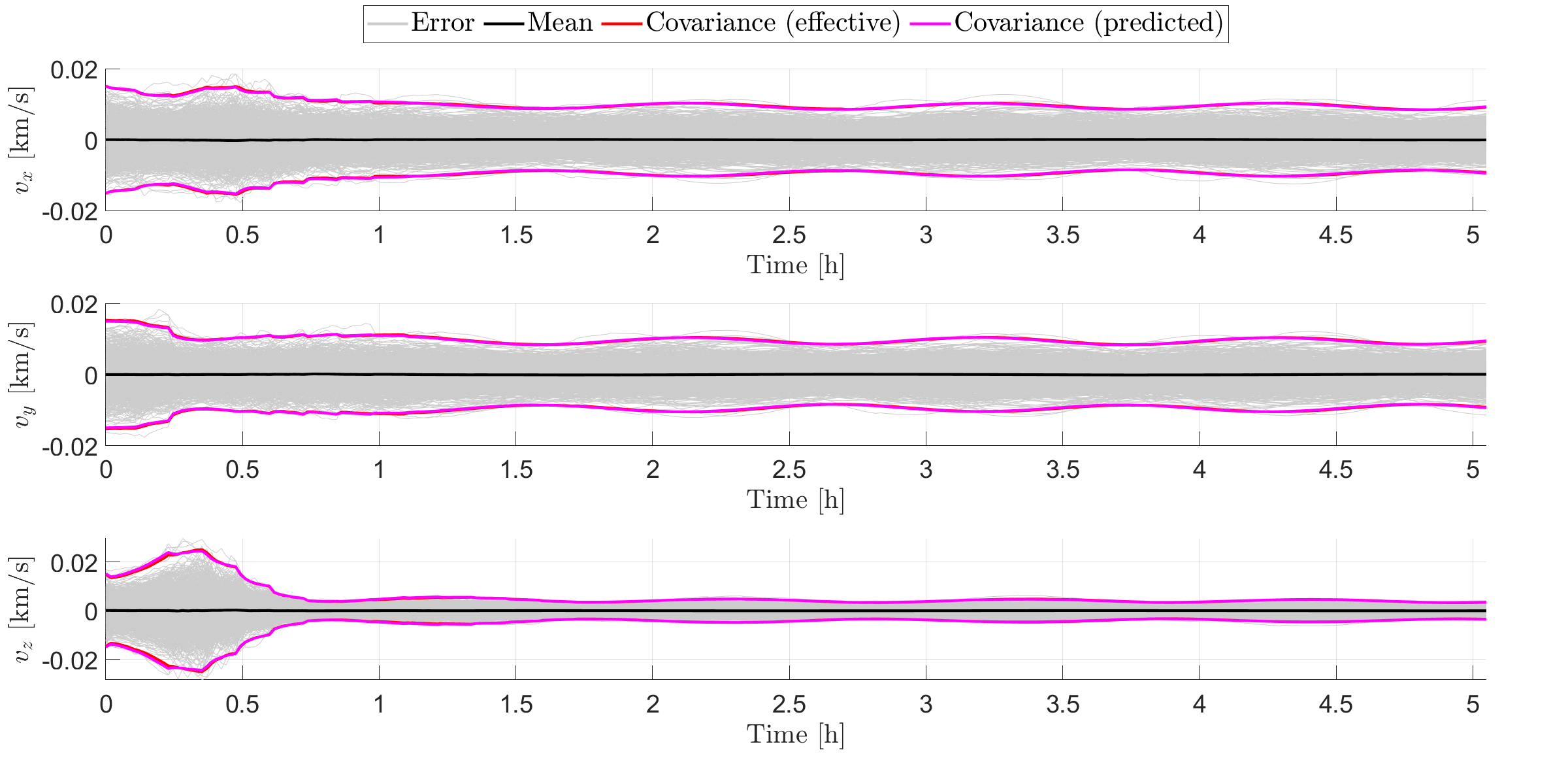}
    \caption{Monte Carlo analysis slave absolute velocity with 1000 runs. Run time of 2 orbits with 6 relative range and range rate measurements between two master absolute measurements.}
    \label{fig:slave_vel}
\end{figure}

\autoref{fig:slave_pos} and \ref{fig:slave_vel} show the result for the position and the velocity of the slave along the three axes. Following the same approach to the above-mentioned figures, the magenta line represents the covariance predicted by the filter, while the red line represents the covariance from the Monte Carlo runs. 

By comparing the master (\ref{fig:master_pos} and \ref{fig:master_vel}) with the slave (\ref{fig:slave_pos} and \ref{fig:slave_vel}), it is evident that the uncertainty in the slave's absolute state is larger than that in the master's. This is a direct consequence of the measurement model; in fact, the master's absolute state is estimated directly from range, azimuth, and elevation measurements, whereas the slave's absolute state is inferred from the master's estimated state and the relative measurements, thereby compounding the uncertainty.

\begin{figure}[h!]
    \centering
    \includegraphics[width=0.99\linewidth]{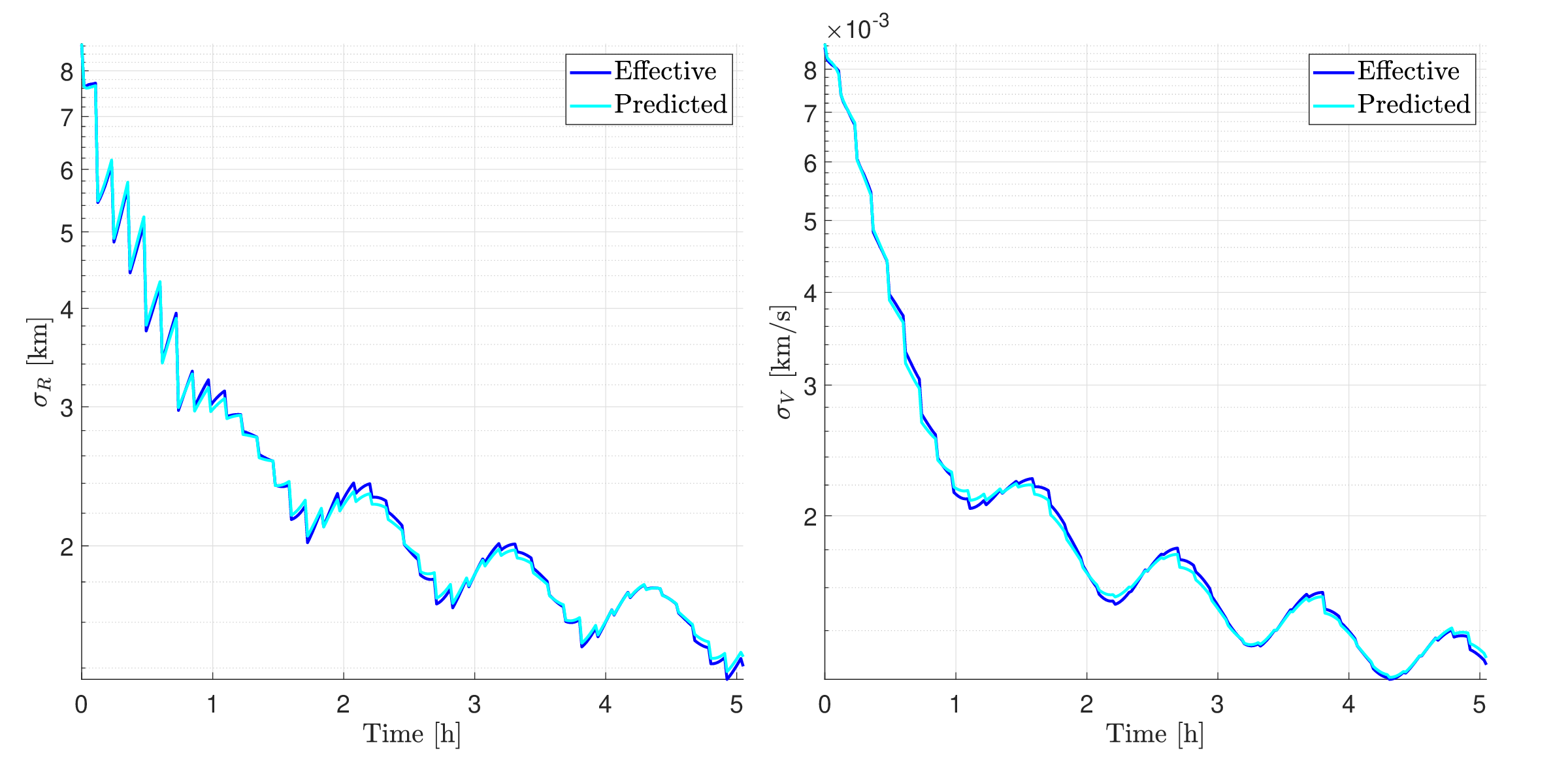}
    \caption{Master's position and velocity standard deviation.}
    \label{fig:master_sigma}
\end{figure}

\begin{figure}[h!]
    \centering
    \includegraphics[width=0.99\linewidth]{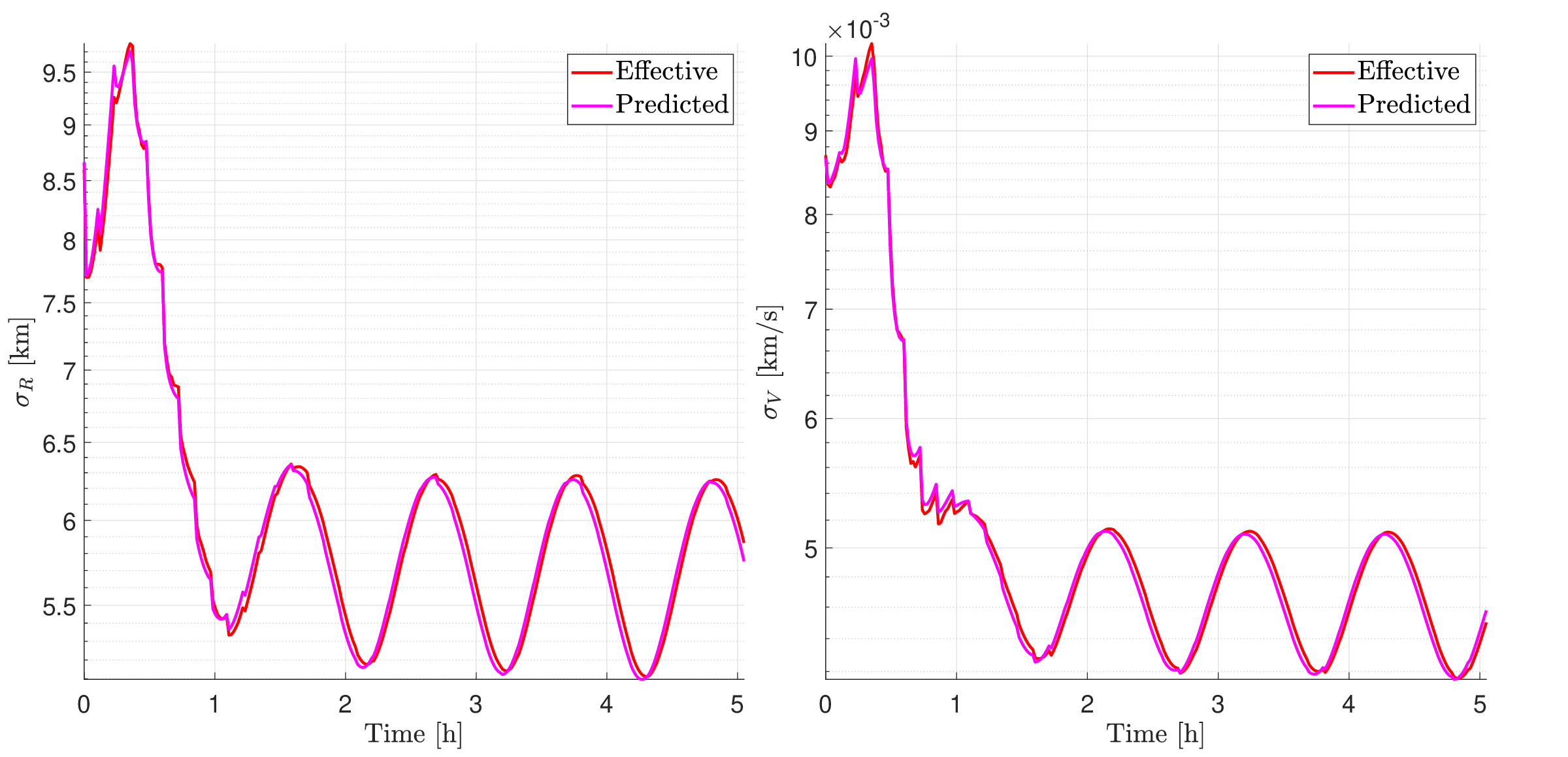}
    \caption{Slave's position and velocity standard deviation.}
    \label{fig:slave_sigma}
\end{figure}

Finally, \autoref{fig:master_sigma} and \autoref{fig:slave_sigma} display the evolution of the position and velocity uncertainties for the master and slave satellites, respectively. The filter not only computes the state vector, but also provides an estimate of its confidence through the covariance matrix, which quantifies the uncertainty that the filter attributes to its own state estimate.

The predicted position and velocity standard deviations are obtained from the diagonal elements of the covariance matrix produced by the UKF. The corresponding standard deviations are computed as

\begin{equation}
\sigma_{\mathsf r}^{\mathrm{UKF}}
=
\sqrt{
\sigma_{\mathsf r_x}^2
+
\sigma_{\mathsf r_y}^2
+
\sigma_{\mathsf r_z}^2
},
\end{equation}

\begin{equation}
\sigma_{\mathsf v}^{\mathrm{UKF}}
=
\sqrt{
\sigma_{\mathsf v_x}^2
+
\sigma_{\mathsf v_y}^2
+
\sigma_{\mathsf v_z}^2
},
\end{equation}

where the component variances are given by the corresponding diagonal terms of the covariance matrix,

\begin{equation}
\sigma_{\mathsf r_x}^2=P_{11},
\qquad
\sigma_{\mathsf r_y}^2=P_{22},
\qquad
\sigma_{\mathsf r_z}^2=P_{33},
\end{equation}

and similarly for the velocity components.

In addition to the covariance predicted by the filter, an effective covariance can be computed from the Monte Carlo (MC) estimation errors. Defining the estimation error of the $i$-th MC run at time step $k$ as the difference between the true and estimated state:

\begin{equation}
\mathbf e_k^{(i)}
= \mathbf x_{k,\mathrm{true}}^{(i)} -
\mathbf x_{k,\mathrm{est}}^{(i)},
\end{equation}

the sample mean error is

\begin{equation}
\bar{\mathbf e}_k
=
\frac{1}{N_{\mathrm{MC}}}
\sum_{i=1}^{N_{\mathrm{MC}}}
\mathbf e_k^{(i)},
\end{equation}

and the empirical covariance matrix is obtained as

\begin{equation}
P_k^{\mathrm{MC}}
=
\frac{1}{N_{\mathrm{MC}}-1}
\sum_{i=1}^{N_{\mathrm{MC}}}
\left(
\mathbf e_k^{(i)}
-
\bar{\mathbf e}_k
\right)
\left(
\mathbf e_k^{(i)}
-
\bar{\mathbf e}_k
\right)^T.
\end{equation}

The corresponding effective position and velocity standard deviations are then computed from the diagonal elements of the empirical covariance matrix,

\begin{equation}
\sigma_{\mathsf r}^{\mathrm{MC}}
=
\sqrt{
(P_k^{\mathrm{MC}})_{11}
+
(P_k^{\mathrm{MC}})_{22}
+
(P_k^{\mathrm{MC}})_{33}
},
\end{equation}

\begin{equation}
\sigma_{\mathsf v}^{\mathrm{MC}}
=
\sqrt{
(P_k^{\mathrm{MC}})_{44}
+
(P_k^{\mathrm{MC}})_{55}
+
(P_k^{\mathrm{MC}})_{66}
}.
\end{equation}

In \autoref{fig:master_sigma} and \autoref{fig:slave_sigma}, the blue (red) curves represent the effective standard deviations obtained from the Monte Carlo simulations, while the cyan (magenta) curves correspond to the uncertainties predicted by the UKF. A close agreement between the two curves indicates that the filter is consistent, meaning that the uncertainty estimated by the filter accurately reflects the actual estimation error observed across the Monte Carlo simulation.

\section{Conclusion and Future Work}
\label{sec:conclusion}
In this paper, we have presented an Unscented Kalman Filter (UKF) framework for cooperative state estimation in a multi-spacecraft formation. The UKF is particularly well-suited for the nonlinear two-body dynamics governing both master and slave satellites in the constellation. Using absolute measurements of the master spacecraft and relative measurements between master and slave, the filter estimates the absolute state of both satellites. The Monte Carlo results confirm filter consistency and demonstrate the ability to accurately estimate the absolute state of a slave spacecraft using only the master's absolute measurements and inter-satellite relative measurements.

Future work will extend this framework to the full constellation dynamics and incorporate a consensus-based update term [\citen{olfati2005distributed, olfati2009kalman}] into the UKF, improving estimation accuracy when a slave has line-of-sight with multiple masters. Consensus-based estimation has already been investigated in related work, with applications to both the EKF [\citen{wang2018decentralized, wang2018extended}] and the UKF [\citen{kaptui2020distributed}], though limited to linearized relative dynamics. The ultimate goal of this research is to integrate the consensus term into the fully nonlinear two-body dynamics framework presented in this paper and to examine the influence of noise measurements on the state space of each master satellite [\citen{servadio2024likelihood}].

\bibliographystyle{AAS_publication}   
\bibliography{references}   

\end{document}